\documentclass[12pt,epsfig,citesort,svgnames,dvipsnames]{article}
\usepackage{multicol}
\usepackage[all]{xy}
\usepackage{graphicx}
\usepackage{todonotes}
\usepackage{tikz-cd}
\usepackage{subfigure}
\usepackage{amsmath}
\usepackage{amssymb}
\usepackage{amsfonts}
\usepackage{amsthm}

\usepackage{amscd}
\usepackage{latexsym}
\usepackage[official]{eurosym}
\usepackage[english]{babel}
\usepackage[T1]{fontenc}
\usepackage[utf8]{inputenc}
\usepackage{authblk}
\usepackage{natbib}
\usepackage{xcolor}
\usepackage{hyperref}
\usepackage[nottoc]{tocbibind}
\hypersetup{
colorlinks=true,
citecolor=WildStrawberry,
anchorcolor=Black,
filecolor=cyan,
menucolor=magenta,
runcolor=cyan,
linkcolor=RoyalBlue,
linktoc=page, 
urlcolor=TealBlue}

\title{\bf {Patterns of Dependence}}
\author{\normalsize Raghav Chari}
\affil{\normalsize \emph{New York University, Gallatin School of Individualized Study, 1 Washington Pl, New York, NY 10003}\\rc6116@nyu.edu}
\author{\normalsize Antonio Vassallo}
\affil{\normalsize \emph{Warsaw University of Technology, Faculty of Administration and Social Sciences, Plac Politechniki 1, 00-661 Warsaw, Poland}\\antonio.vassallo@pw.edu.pl}

\date{}

\begin{document}
\maketitle

\begin{abstract}
This paper uses rotational frame-dragging in general relativity, as measured
by the Gravity Probe B experiment, to examine how dependence relations operate in scientific representation. We develop a layered Structural Equation Model (SEM) of the experiment, distinguishing the target-system configuration, the descriptive machinery used to model it, and the measurement procedures through which the effect is empirically accessed. The SEM displays the topology of the dependence network by representing directed dependencies among the variables involved in the GP-B analysis. A complementary hybridization analysis then characterizes the metaphysical profiles of those dependencies by locating them in a conceptual space of determination. Familiar idioms such as causation, grounding, constitution, and nomological constraint are treated as stable regions of that space, with hybrid cases occupying intermediate positions. Frame-dragging is a particularly revealing case because its target-level dependence combines physical, nomically mediated, and constraint-like features in a way that crosses standard classificatory boundaries. We use this case to develop an abductive argument for dependence monism: successful explanations often move through dependencies with different profiles while retaining a single explanatory structure. Monism accounts for this coherence by treating those profiles as articulations of one underlying determination structure, thereby combining explanatory unity with an economy of metaphysical primitives.
\end{abstract}

\tableofcontents

\section{Introduction}\label{sec:1}

In recent years, the metaphysics of science has witnessed growing interest in
the structural underpinnings of dependence relations across physical theories.
Within this trend, a key objective has been to clarify how different forms of
dependence---causal, grounding-like, nomological, constitutive, and
others---relate to one another and to the physical systems they are used to
describe \citep[see, e.g., the discussion in][]{556}. A central question is whether these
forms mark distinct metaphysical primitives or different articulations of a
deeper pattern of determination \citep[cf.][for some relevant voices in this debate]{471,785,472}.

This paper contributes to that line of inquiry by focusing on a well-understood and experimentally realized physical system: the phenomenon of rotational frame-dragging in general relativity as measured by the Gravity Probe B satellite experiment \citep{554}. We use this case study as a concrete testbed for examining how dependence relations are articulated and interpreted within scientific practice. More specifically, we draw on and adapt the formal tools of structural equation modeling (SEM), originally developed in the context of causal inference \citep[see][for general background]{513}, to map the network of dependencies through which the frame-dragging effect is theoretically modeled and empirically accessed in this experimental setting.

Our case study proceeds by constructing a layered SEM distinguishing three functional roles within the relevant modeling episode: ontological, descriptive, and observational. The ontological layer concerns the physical configuration treated as the target of the model; the descriptive layer contains the formal and modeling structures used to represent that configuration; the observational layer concerns the empirical interfaces through which frame-dragging is detected and quantified. These roles are analytically distinct, but they should not be understood as mutually exclusive metaphysical strata. The identification of the target system is itself theoretically mediated, and a single item may enter the analysis under more than one role. The distinction nevertheless remains useful because it makes explicit how physical posits, representational resources, and empirical procedures are coordinated within a scientific investigation.

The SEM supplies an abstract map of this dependency architecture: it displays
which variables are connected and how the relevant paths of dependence are
organized. The metaphysical character of those paths requires further
analysis. For that task, we supplement the SEM with the hybridization
framework developed in \citet{816}. This framework represents determination
relations through profiles defined along metaphysically salient dimensions,
thereby allowing causal, grounding-like, nomological, and other features to be
compared within a unified space. The two tools are complementary: the SEM
captures the topology of the dependence network, while the hybridization
analysis characterizes the links that compose it.

Within this framework, our central claim is that familiar distinctions between
causal, grounding-like, nomological, constitutive, and related forms of
dependence reflect different ways of organizing and navigating a single
underlying structure. These idioms remain indispensable in scientific
explanation, while their usefulness need not require a corresponding plurality
of metaphysically fundamental relations. The hybridization framework makes
this point precise by treating familiar dependence notions as stable regions
within a multidimensional determination space. Different variables,
approximation schemes, and explanatory aims bring different features of the
same dependence network into view.

We develop this claim by treating the organization of scientific modeling and
experimental analysis as a source of metaphysical evidence. The combined SEM
and hybridization analysis provides the route from scientific representation
to metaphysical interpretation: the SEM displays how physical configurations,
representational structures, and empirical inferences are coordinated in the
Gravity Probe B analysis of frame-dragging, while the hybridization framework
characterizes the profiles of the dependence links thereby identified. This
yields an abductive case for \emph{dependence monism}: the view that our
familiar dependence idioms articulate regions of a single underlying
determination structure.

Our overall aim is to show how metaphysical interpretation can be disciplined
by the structure of scientific practice. The resulting framework offers a
general strategy for interpreting physical theories metaphysically while
remaining faithful both to the details of modeling and to the demands of
philosophical rigor.

\section{Frame-Dragging and the Structure of Dependence}\label{sec:2}

Rotational frame-dragging is the general-relativistic effect whereby a rotating mass influences the local structure of inertial frames. In practice, the effect is encoded in the emergence of off-diagonal (time--space) terms in the spacetime metric. In the weak-field, slow-rotation regime relevant for terrestrial and near-Earth tests, these terms admit a useful interpretation within the framework of \emph{gravitoelectromagnetism}. This is an approximation scheme in which the Einstein field equations, linearized around a flat background and evaluated for slowly moving sources and test bodies, take a form formally analogous to Maxwell’s equations for electromagnetism. In this analogy, mass density plays a role analogous to electric charge density, while mass currents give rise to a ``gravitomagnetic'' field in close parallel to the magnetic field generated by electric currents (see \citealp[][especially Ch.~6]{495}).

Gravitoelectromagnetism is an approximation to general relativity, valid
under specific conditions. Within this regime, however, the analogy provides substantial physical insight. In particular, it highlights the basic physical idea underlying frame-dragging: mass currents contribute to spacetime geometry, producing a systematic tendency for nearby freely falling frames or test gyroscopes to precess relative to distant inertial directions.

A standard way to display the structure of the effect is via linearized gravity, where the spacetime metric $g_{\mu\nu}$ is written as a small perturbation \(h_{\mu\nu}\) around a fixed Minkowski background \(\eta_{\mu\nu}\), so that \(g_{\mu\nu}=\eta_{\mu\nu}+h_{\mu\nu}\).\footnote{Throughout this discussion we adopt Einstein's summation convention and we work in geometrized units with $G=c=1$. Greek indices range over spacetime components $0-3$, while Latin indices range over spatial components $1-3$.} Introducing the trace-reversed perturbation
\begin{equation}
\bar{h}_{\mu\nu}=h_{\mu\nu}-\tfrac{1}{2}\eta_{\mu\nu}\,\eta^{\alpha\beta}h_{\alpha\beta},
\end{equation}
the linearized Einstein equations simplify; in Lorenz gauge they take the form
\begin{equation}
\square \bar{h}_{\mu\nu}=-16\pi T_{\mu\nu},
\end{equation}
where \(T_{\mu\nu}\) is the stress--energy tensor of the source. The retarded solution is given by an integral over the source,
\begin{equation}
\bar{h}_{\mu\nu}(t,\mathbf{x}) = 4 \int \frac{T_{\mu\nu}(\tau, \mathbf{x}')}{|\mathbf{x}-\mathbf{x}'|} \, d^3x',
\quad \tau = t - |\mathbf{x}-\mathbf{x}'|.
\end{equation}
In the stationary, weak-field, slow-motion regime relevant here, retardation effects can be neglected to the order considered, and the resulting field is determined by the source distribution on a chosen spacelike hypersurface. For the $0i$ components this reduces to
\begin{equation}
\nabla^2 \bar{h}_{0i} = 16\pi \rho v^i,
\end{equation}
with the corresponding solution
\begin{equation}
\bar{h}_{0i}(\mathbf{x}) = -4 \int \frac{\rho(\mathbf{x}') v^i(\mathbf{x}')}{|\mathbf{x}-\mathbf{x}'|}\, d^3x',
\end{equation}
where the integrand encodes the local density $\rho$ and three-velocity $v^i$ of the rotating body. Thus, in this regime, the \(0i\) components are sourced by mass currents  \(\rho v^i\). 

The dragging effect is closely tied to the total angular momentum of the matter distribution,
\begin{equation}
J^k = \epsilon^{kij} \int x_i T^0_{\;\, j} \, d^3x, 
\end{equation}
where $\epsilon^{kij}$ is the three-dimensional Levi-Civita symbol and
$T^{0}{}_{j}$ denotes the momentum density of the source. In the
gravitomagnetic regime just described, one has $T^{0}{}_{j} \approx \rho v_j$, so that, in vector notation,
\begin{equation}
\mathbf{J} = \int \mathbf{x} \times (\rho \mathbf{v})\, d^3x .
\end{equation}
This relation makes explicit that the off-diagonal metric components $h_{0i}$ are sourced by the flux of momentum in the rotating system. Passing to spherical coordinates $\{t,r,\theta,\phi\}$ and evaluating outside the matter distribution leads to the weak-field Kerr-like metric
\begin{equation}
ds^2 = -\left(1 - \frac{2M}{r}\right)dt^2 + \left(1 - \frac{2M}{r}\right)^{-1}dr^2 
+ r^2(d\theta^2 + \sin^2\theta \, d\phi^2) - \frac{4J}{r}\sin^2\theta \, dt\, d\phi.
\end{equation}
The off-diagonal term $h_{t\phi}$ can be viewed as a ``dragging potential'' in direct analogy with the magnetic vector potential $\mathbf{A}$ in electrodynamics,
\begin{equation}\label{eq:drpot}
\mathbf{A} = \left(0,0,-\frac{2J}{r}\sin^2\theta\right).
\end{equation}
The precession frequency of a test gyroscope is given by the curl of this potential,
\begin{equation}
\boldsymbol{\Omega} = -\tfrac{1}{2}\nabla \times \mathbf{A}.
\end{equation}

\begin{figure}
    \centering
    \subfigure[]{\includegraphics[width=0.66\textwidth]{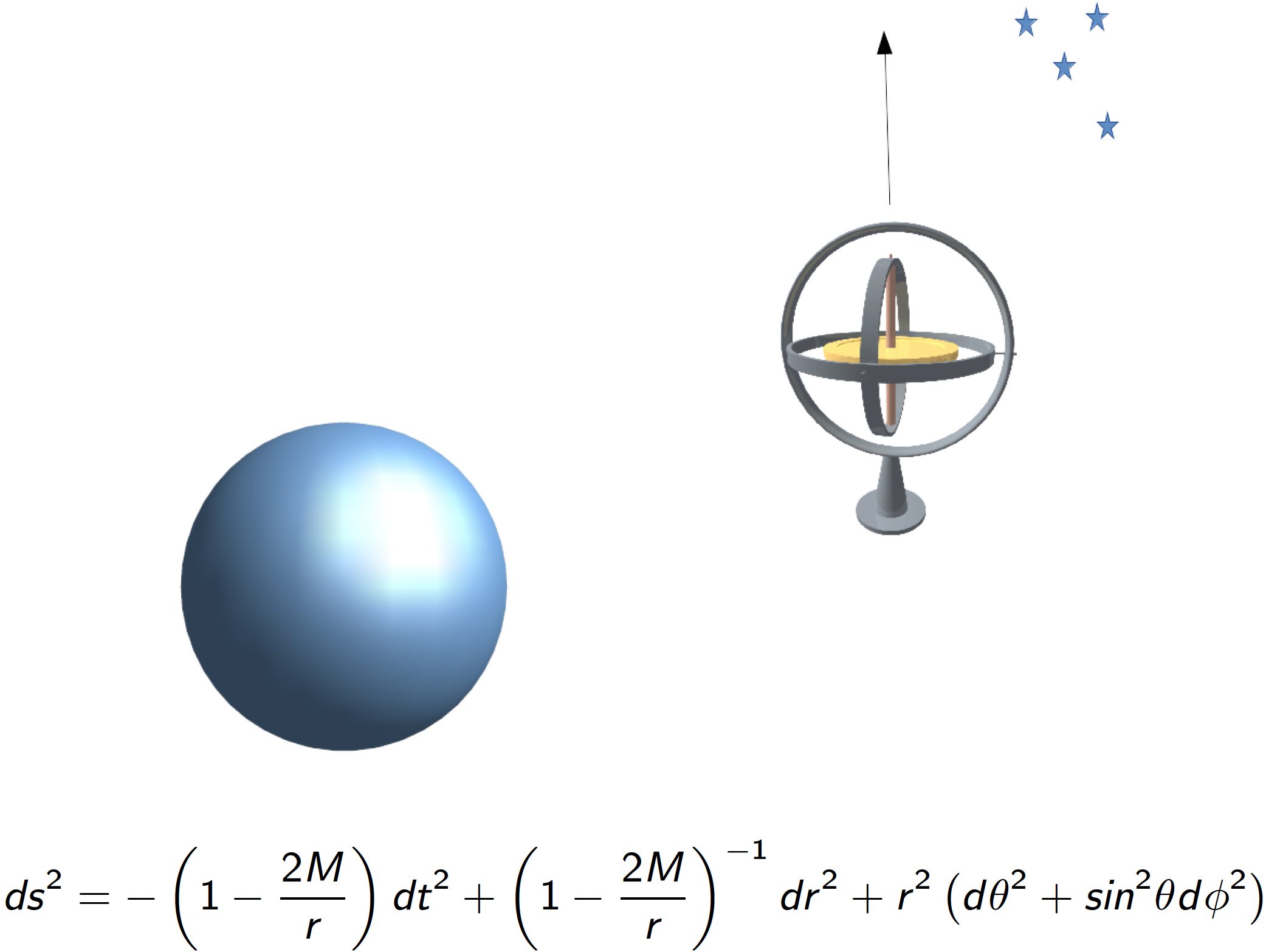}} 
    \subfigure[]{\includegraphics[width=0.75\textwidth]{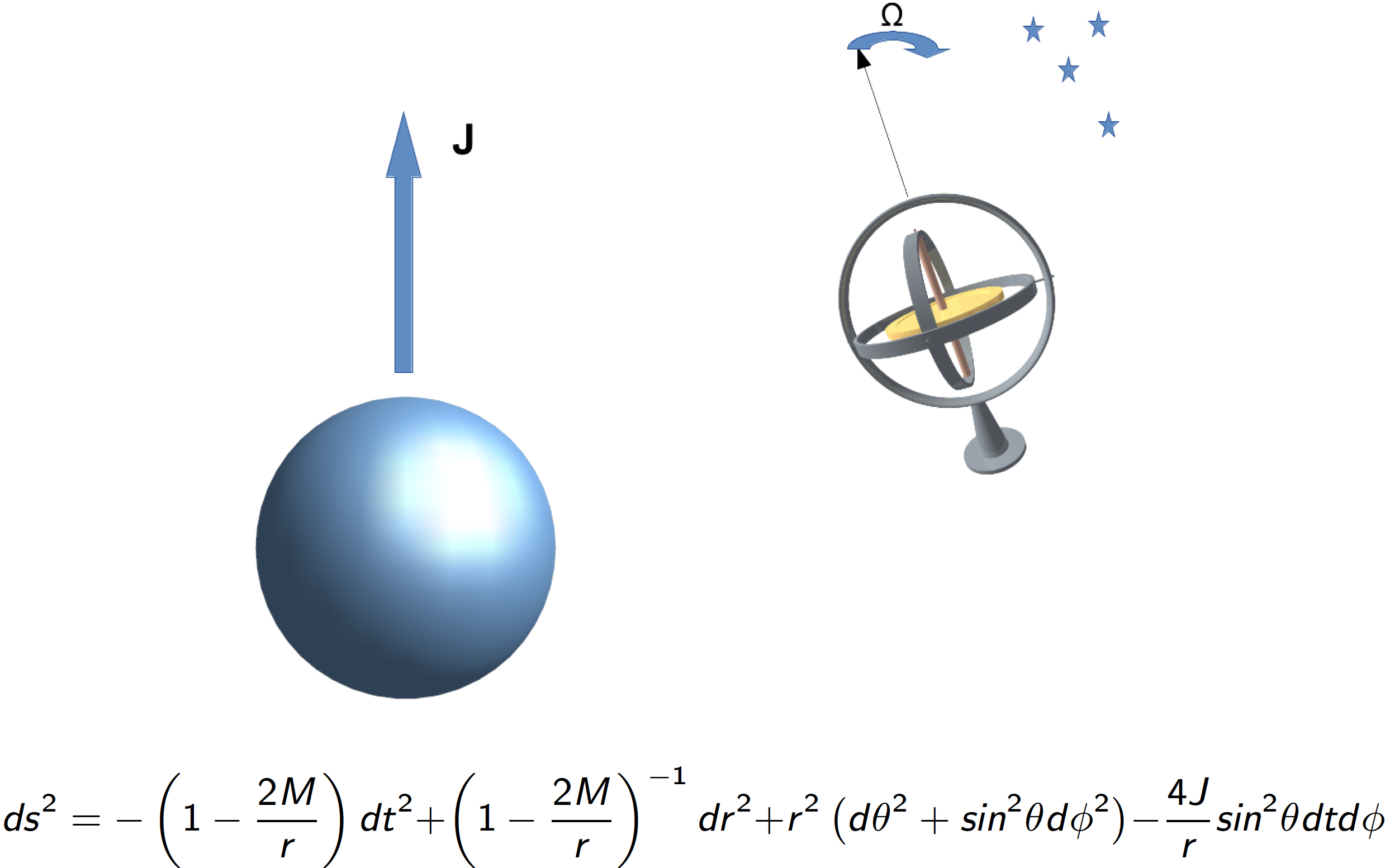}} 
    \caption{Schematic illustration of gyroscope precession with and without frame-dragging. 
(\textbf{a}) A gyroscope in orbit around a non-rotating, spherically symmetric mass defines a local inertial frame whose spin axis remains fixed relative to distant stars. In this case the exterior spacetime is described (in the weak-field regime) by the Schwarzschild metric, and no gravitomagnetic effects arise. (\textbf{b}) When the central mass rotates with angular momentum $J$, the local inertial frames are dragged with respect to asymptotic inertial directions. A gyroscope’s spin axis then undergoes a secular precession with angular velocity $\Omega$ relative to distant stars. In the weak-field, slow-rotation regime this effect is captured by an additional off-diagonal term in the metric (the gravitomagnetic or frame-dragging sector of the Kerr metric).}
\label{fig:frmdrg}
\end{figure}

A schematic illustration of gyroscope precession with and without frame-dragging is given in Figure~\ref{fig:frmdrg}. 

This brief physical sketch is sufficient for our purposes: we require only the
conceptual backbone that connects (i) rotating matter distributions, (ii) the
resulting spacetime structure, including an off-diagonal ``dragging'' term,
and (iii) an empirically accessible precession signature. The details of how such terms are computed in specific coordinate systems, gauges, or approximation schemes will not matter for the philosophical use we make of the case study. Detailed technical analyses of the influence of rotating masses on inertial structure, including the role of extended distributions, can be found in the literature on frame-dragging and Machian effects; see, e.g., \citet{496,497,499}.

Our aim is to use a concrete experimental realization of frame-dragging to clarify the structure of dependence operative in scientific explanation. To that end, we employ a layered version of the SEM framework. Very briefly, a SEM represents a system in terms of variables connected by directed relations, typically displayed as a graph. Nodes correspond to variables of interest;
arrows encode systematic dependency claims, often understood counterfactually in the sense that variation in an upstream variable would be associated, according to the model, with systematic variation downstream. SEMs thereby separate the topology of a dependency network from the particular equations, principles, or computational procedures used to justify its links.

In the present context, the principal advantage of SEMs is that they make explicit an architecture that is ubiquitous in physical inquiry but often left implicit. We distinguish an ontological role, concerning the physical configuration treated as the target of the model; a descriptive role, concerning the theoretical structures used to represent that configuration;
and an observational role, concerning the data and inferential procedures through which the phenomenon is detected and quantified. These roles do not constitute self-standing metaphysical levels, and their assignment is relative to the modeling episode under consideration. They nevertheless identify genuine differences in how elements enter
scientific explanation. The SEM records how those elements are connected,
thereby fixing the topology that the remainder of the paper interprets. For a
more detailed earlier SEM treatment of frame-dragging as a dependence case
study, including discussion of how such diagrams can be interpreted beyond
standard causal and grounding categories, see \citet{557}.

The layered SEM framework also allows us to distinguish a generic notion of dependence from the more structured notion of determination that will matter for the metaphysical argument. We use \emph{dependence} broadly for a systematic directed connection represented within the model: fixing or varying one element makes a systematic difference to another
according to the relevant modeling assumptions. This thin notion covers links with different immediate functions. Within the descriptive layer, for example, the stress--energy representation, the angular momentum parameter, the off-diagonal metric term, and the predicted precession rate are connected by mathematical and nomic constraints. Across layers, links may instead record representation, calibration, or empirical access.

A \emph{determination} relation has a richer profile. It supports explanatory
direction and carries features concerning diachronicity, local mediation,
modal robustness, nomic mediation, priority asymmetry, and conventional or
methodological mediation. A SEM records the directed connections licensed
within a modeling episode. Their fuller metaphysical profiles depend on the
physical, mathematical, representational, and experimental considerations that
license those connections. Thus the same diagram can contain target-level,
model-internal, representational, and measurement-inferential links while
preserving the differences among them. The graph provides the topology; the
profile analysis developed in Section~\ref{sec:3} characterizes the links that
compose it.

This layered perspective comes into focus when we turn to the concrete  case of the Gravity Probe~B (GP-B) experiment. In what follows, the discussion is pitched at a level of detail suited to an interdisciplinary readership. The presentation emphasizes those aspects of the experiment that are directly relevant for bringing out the dependence structure at issue, while leaving aside engineering and statistical details that are not required for the philosophical analysis.

GP-B was designed to measure the relativistic precession of near-ideal gyroscopes in Earth orbit, including the small frame-dragging contribution induced by Earth's rotation.\footnote{The total relativistic precession measured by GP-B contains both the
larger geodetic contribution, associated with Earth's mass and the gyroscope's
orbital motion through the curved spacetime, and the much smaller
frame-dragging contribution associated with Earth's rotation. Only the latter
is encoded by the off-diagonal gravitomagnetic term $h_{t\phi}$. For
simplicity, we focus here on this frame-dragging component.} Conceptually, the experiment implements the following strategy. One prepares spinning gyroscopes as close as possible to torque-free test bodies and places them in a controlled orbital environment. One then tracks the long-term drift of the gyroscope spin axes relative to a distant reference direction (implemented via an onboard telescope locked to a guide star, the variable binary system IM Pegasi\footnote{IM~Pegasi was selected as the guide star because it is a strong radio emitter whose position can be tracked with very high precision using Very Long Baseline Interferometry (VLBI). Its radio signal allows the spacecraft telescope pointing to be related to the positions of distant quasars, which define an effectively inertial reference frame at cosmological distances. In this way, IM~Pegasi serves as a practical intermediary between the local experimental setup and a quasi--``fixed'' reference direction at infinity.}), and infers a secular precession rate. 

Two features of GP-B are especially salient for our purposes.
First, the observable that ``carries'' frame-dragging is an
inferred drift rate extracted from long time series of
SQUID gyroscope signals\footnote{A superconducting quantum interference device (SQUID) is a highly sensitive detector of magnetic flux. In
GP-B it tracked the orientation of a gyroscope through the
magnetic moment of its superconducting rotor \citep{554}.} and telescope-pointing information. Second,
the extraction of that drift rate requires considerable
descriptive work, including reference-frame conventions,
instrument models, and calibration assumptions. Boundary and
asymptotic conditions select the theoretical solution with
which the inferred drift is compared. This is the kind of
structure that a layered SEM can make explicit.

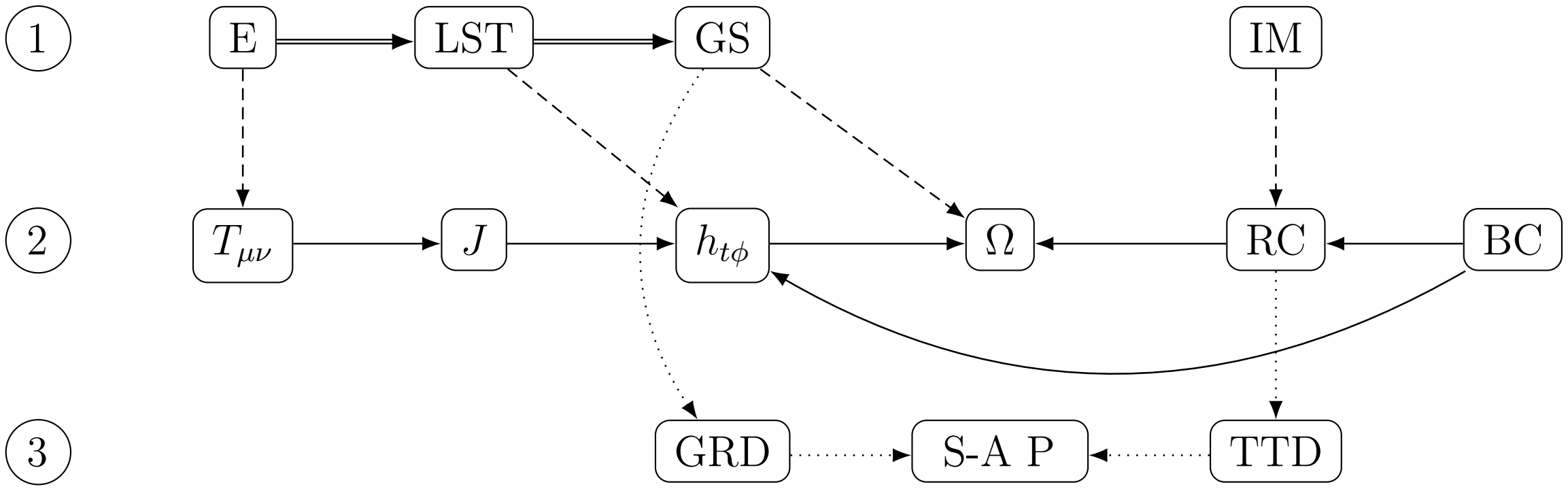
\begin{figure}[h]
\centering
\begin{tikzcd}[
  row sep=3.2em,
  column sep=2.85em,
  cells={nodes={draw, rounded corners, align=center}},
  arrows={-Latex}
]
|[draw, circle, inner sep=1pt]| \phantom{.}1
&\text{E}\arrow[r, double]\arrow[d, dashed]
& \text{LST}\arrow[r, double]\arrow[dr, dashed]
&\text{GS}\arrow[dr, dashed]\arrow[dd, dotted, bend right=35]
&
& \text{IM}\arrow[d, dashed]
&
\\
|[draw, circle, inner sep=1pt]| \phantom{.}2
&$T_{\mu\nu} $\arrow{r}
& $J$\arrow{r}
& $h_{t\phi}$\arrow{r}
& $\Omega$
& \text{RC}\arrow{l}\arrow[d, dotted]
& \text{BC}\arrow{l}\arrow[lll, bend left=30]
\\
|[draw, circle, inner sep=1pt]| \phantom{.}3
&
&
&\text{GRD}\arrow[r, dotted]
& \text{\phantom{.}S-A P}
& \text{TTD}\arrow[l, dotted]
&
\end{tikzcd}
\caption{Layered SEM for the GP-B frame-dragging analysis.
Horizontal bands mark functional roles. Double arrows represent
a proposed physical ordering within stationary and test-body
assumptions; solid arrows mark model constraints; dashed arrows
anchor model quantities in the target; dotted arrows mark the
production of a measurement record or an inferential link. GRD and TTD jointly inform the inferred spin-axis precession, which is subsequently compared with the prediction \(\Omega\).}
\label{fig:sem_plot}
\end{figure}

Figure~\ref{fig:sem_plot} presents a deliberately simplified SEM for the GP-B measurement of frame-dragging. Its three layers mark functional roles within this modeling
episode. The ontological layer \raisebox{.5pt}{\textcircled{\raisebox{-.9pt} {1}}} collects the physical configuration treated as the target of the analysis: the rotating Earth, the local spacetime structure
along the satellite worldline, the gyroscope, and IM Pegasi as a physical guide-star source. Their inclusion in this layer does not suggest that they are identified independently of theory. ``Local spacetime structure'', for example, is specified through the resources of general relativity, while the experimental significance of IM Pegasi depends on the reference-frame construction in which it is used.

The descriptive layer \raisebox{.5pt}{\textcircled{\raisebox{-.9pt} {2}}} contains the representations through which the relevant
features of the target system are expressed and parametrized: the stress--energy tensor $T_{\mu\nu}$, Earth's angular momentum $J$, the off-diagonal metric component $h_{t\phi}$, and the predicted precession rate $\Omega$. Boundary and asymptotic conditions select the relevant class of solutions, while reference-frame and calibration conventions connect those solutions to the experimental implementation. These two functions should be distinguished, even though both constrain the application of the model.

The observational layer
\raisebox{.5pt}{\textcircled{\raisebox{-.9pt}{3}}}
contains the recorded and inferred quantities through which
the effect is empirically accessed: SQUID gyroscope readouts
(GRD), telescope-tracking data (TTD), and the inferred
secular drift of the gyroscope spin axis (S-A P). Here too
the assignment is role-relative. The gyroscope and readout
device are physical components of the experiment, whereas
the reconstructed spin-axis drift is an output of measurement
and analysis. The layers therefore distinguish ways in
which items enter the analysis rather than kinds of entity
from which reality is composed.

The arrows in Figure~\ref{fig:sem_plot} encode directed dependencies whose immediate functions vary. Double arrows represent target-level determination as encoded by the physical theory; their precise metaphysical profile will be examined below. Single solid arrows track formal or model-internal determination and constraint. Dashed cross-layer arrows register how descriptive variables represent features of the target system, while dotted arrows concern calibration, measurement, and inference. Taken together, these links display the organization of a unified scientific account of the effect.

\begin{table}[ht]
\centering
\renewcommand{\arraystretch}{0.95}
\resizebox{\textwidth}{!}{%
\begin{tabular}{lll}
\hline
\textbf{Node} & \textbf{Meaning} & \textbf{Layer} \\
\hline
\text{E} & Earth (rotating mass distribution) & Target system (ontological role) \raisebox{.5pt}{\textcircled{\raisebox{-.9pt} {1}}} \\
\text{LST} & Local spacetime structure along the satellite worldline & Target system (ontological role) \raisebox{.5pt}{\textcircled{\raisebox{-.9pt} {1}}} \\
\text{GS} & Gyroscope spin state and orbital worldline & Target system (ontological role) \raisebox{.5pt}{\textcircled{\raisebox{-.9pt} {1}}} \\
\text{IM} & IM Pegasi (physical guide-star source) & Target system (ontological role) \raisebox{.5pt}{\textcircled{\raisebox{-.9pt} {1}}} \\
\hline
$T_{\mu\nu}$ & Stress--energy tensor (effective source description) & Theoretical model (descriptive role) \raisebox{.5pt}{\textcircled{\raisebox{-.9pt} {2}}} \\
$J$ & Earth's angular momentum (source parameter) & Theoretical model (descriptive role) \raisebox{.5pt}{\textcircled{\raisebox{-.9pt} {2}}} \\
$h_{t\phi}$ & Off-diagonal dragging term / gravitomagnetic sector (schematic) & Theoretical model (descriptive role) \raisebox{.5pt}{\textcircled{\raisebox{-.9pt} {2}}} \\
$\Omega$ & Predicted frame-dragging precession rate (model quantity) & Theoretical model (descriptive role) \raisebox{.5pt}{\textcircled{\raisebox{-.9pt} {2}}} \\
\text{BC} & Boundary and asymptotic conditions selecting the relevant solution & Theoretical model (descriptive role) \raisebox{.5pt}{\textcircled{\raisebox{-.9pt} {2}}} \\
\text{RC} & Reference-frame and calibration conventions & Theoretical model (descriptive role) \raisebox{.5pt}{\textcircled{\raisebox{-.9pt} {2}}} \\
\hline
\text{GRD} & Gyroscope SQUID readout (recorded spin orientation signal) & Measurement/inference (observational role) \raisebox{.5pt}{\textcircled{\raisebox{-.9pt} {3}}} \\
\text{TTD} & Telescope tracking data (spacecraft pointing vs.\ guide star) & Measurement/inference (observational role) \raisebox{.5pt}{\textcircled{\raisebox{-.9pt} {3}}} \\
\text{S-A P} & Spin-axis precession (inferred secular spin-axis drift) & Measurement/inference (observational role) \raisebox{.5pt}{\textcircled{\raisebox{-.9pt} {3}}} \\
\hline
\end{tabular}%
}
\caption{Key for the GP-B SEM diagram in Fig.~\ref{fig:sem_plot}.}
\label{tab:node-key}
\end{table}

The metaphysical question is how this organized network should be understood.
One reading treats its links as instances of categorically distinct primitive
relations. Another treats them as determination profiles within a connected
structure. Adjudicating between these readings requires a more fine-grained
account of the links themselves.

\section{SEM Topology and Determination Profiles}\label{sec:3}

The dependence map represented by the layered SEM just introduced is also an
explanatory map of the GP-B frame-dragging analysis. Its directed paths
indicate how one element in the modeling episode can figure in an account of
another. In this sense, the dependence language at issue is tied to
explanation: to say that the
dragged local spacetime geometry determines the gyroscope's precession rate is
to say that the gyroscope precesses \emph{because} the local geometry is
dragged in the relevant way. The same explanatory route also involves descriptive and observational links: SQUID gyroscope readouts, telescope-pointing information, and calibration procedures support an inferred drift rate, which is compared with the theoretical prediction. This is already philosophically useful,
since it shows that the GP-B explanation proceeds through links with different
immediate functions. The metaphysical character of these links requires a further
step. A SEM graph can show that $Y$ depends on $X$ according to a model, but that
directed structure does not by itself fix the metaphysical profile of the
dependence. This is because the same formal SEM structure can represent
different forms of dependence according to the principles that license its
arrows: the profile may be causal, grounding-like, nomological, constitutive,
inferential, or mixed.

For example, a simple equation $Y \overset{\leftarrow}{=} X$, where the
arrow represents the direction of determination, may model causal dependence
when $X$ records whether a stone is thrown at a window ($X = 1$) or not
($X = 0$), and $Y$ records whether the window shatters ($Y = 1$) or not
($Y = 0$). A structurally similar equation may represent a grounding-like dependence
when $X$ is the existence of Socrates and $Y$ is the existence of singleton
Socrates. The graph fixes the directed structure of the dependency, while the
metaphysical interpretation depends on the character of the link. SEM
therefore supplies the skeleton of the dependence network. What is still
needed is an account of how the links in that network should be
metaphysically classified.

To characterize those profiles, we draw on the hybridization framework
developed in \citet[sec.~3.1]{816}. The framework is intensional: it
represents a determination relation by the features in virtue of which it has
the character it has. A purely extensional representation, understood as a set of ordered pairs,
registers which \emph{relata} are connected while leaving the relevant mode
of connection largely unarticulated. The hybridization framework is based on
a conceptual-spaces approach, which supplies a way of representing precisely
this missing intensional structure. In its original
setting \citep{761}, a conceptual space represents a domain by
means of qualitative dimensions---for example, hue, saturation, and brightness
in the color domain. Items are located as points or regions: different shades
of red occupy points within a convex region of color space. Distance in the
space corresponds to similarity with respect to the relevant features: a shade
of orange, for instance, lies closer to the red and yellow regions than to the
blue region. Applied to metaphysical determination, the proposal is that familiar
dependence notions can be represented by their profiles along metaphysically
salient dimensions, thereby individuating regions of a broader determination
space.

To make the key idea explicit, let $R$ be the determination relation under
consideration. As a schematic representation of its profile, we can use the
ordered tuple

\[
\Pi(R)=\langle D_{\tau}(R),L(R),M(R),N(R),P(R),C(R)\rangle .
\]

Here $D_{\tau}$ tracks diachronicity: it is high when the relation
essentially involves temporal development between the \emph{relata}, intermediate
when temporal ordering enters some realizations without defining the relation
as such, and low when the relation is synchronic or atemporal. $L$ tracks
local mediation. High values correspond to dependence through local
propagation, contact, or field-mediated transfer; low values correspond to
global or solution-wide constraint. $M$ tracks modal robustness: roughly, the
range of possible worlds, or admissible variations, across which the relevant
connection between the \emph{relata} obtains. A relation high on $M$ is
metaphysically necessary, or close to necessary relative to the background
conditions under consideration; a relation low on $M$ is stable only across a
narrower range of possibilities. $N$ tracks nomic mediation, namely the
extent to which the relation is stabilized by laws or lawlike structures. $P$
tracks priority asymmetry: it is high when one \emph{relatum} is always more
fundamental or ontologically prior to the other, intermediate when priority
is partial or context-dependent, and low when the \emph{relata} stand in no such
priority ordering. $C$ tracks conventional or methodological mediation, as in reference-frame
conventions, calibration procedures, and other rule-governed elements of
scientific representation.

This representation carries no commitment to exact numerical values. Its function is to make explicit which features are
doing the classificatory work in a given case. The dimensions themselves may be specified in different ways. For instance, a
theorist who rejects degrees of fundamentality may treat $P$ as discrete,
while a theorist who accepts gradations of priority may treat it as
continuous. Similarly, modal robustness can be represented with more structure
than a simple necessary/contingent switch permits. Many complex dependence
chains combine necessary and contingent links. 


Paradigmatic causal relations, such as a spark igniting a fire, occupy one
stable region of the space: they are high in diachronicity, local mediation,
and nomic mediation, and low in priority asymmetry and conventional
mediation. Paradigmatic grounding relations, such as the dependence of a
set's existence on the existence of its members, occupy another region: they
are low in diachronicity, local mediation, nomic mediation, and conventional
mediation, and high in modal robustness and priority asymmetry. These are
prototypes rather than exhaustive definitions. Their importance lies in
providing clear reference points for locating less standard cases.

The GP-B diagram contains links with different profiles. Table~\ref{tab:profiles}
gives a schematic representation of some of them.

\begin{table}[h]
\centering
\resizebox{\textwidth}{!}{%
\begin{tabular}{lcccccc}
\hline
Link or profile & $D_{\tau}$ & $L$ & $M$ & $N$ & $P$ & $C$ \\
\hline
Paradigmatic causation & high & high & medium/high & high & low & low \\
Paradigmatic grounding & low & low & high & low & high & low \\
Target-level frame-dragging & low/medium & low/medium & medium & high & low & low \\
Model-internal constraint & low & low & medium/high & high & low & medium \\
Measurement/inference link & medium & medium & medium & medium & low & high \\
\hline
\end{tabular}
}
\caption{Schematic determination profiles for selected links and prototypes.
The entries are qualitative and comparative. $D_{\tau}$ tracks diachronicity,
$L$ local mediation, $M$ modal robustness, $N$ nomic mediation, $P$ priority
asymmetry, and $C$ conventional or methodological mediation.}
\label{tab:profiles}
\end{table}

The row for target-level frame-dragging captures the point developed in
detail in earlier work on dependence in general relativity and on Machian
frame-dragging \citep{582,557}. The relation between Earth's rotation, local spacetime structure, and
gyroscope spin behavior is physically substantive and nomically mediated. In
the regime used for the GP-B analysis, the dependence is also
constraint-like. It is not naturally modeled as a local diachronic process in
which Earth's rotation first produces a later gyroscope response. Rather, the relevant off-diagonal metric sector is
fixed by the source distribution on a chosen spacelike hypersurface, together
with the appropriate boundary and asymptotic conditions. That metric structure
then fixes the predicted frame-dragging precession relative to the relevant
reference-frame construction. Its profile therefore occupies an intermediate
region of the determination space. It overlaps with outer areas of the causal
region, insofar as it is physical and nomically mediated, and with outer areas
of the grounding region, insofar as it is constraint-like and non-diachronic. Yet it is absorbed by neither
prototype. Just as shades of orange occupy a region of color space that lies
between red and yellow without collapsing into either, target-level
frame-dragging occupies a region between paradigmatic causation
and paradigmatic grounding.

The remaining rows illustrate how the SEM's arrow-types can be compared
without erasing their differences. A model-internal link such as
$J \rightarrow h_{t\phi}$ or $h_{t\phi}\rightarrow \Omega$ is formal and
model-relative, and it also inherits nomic significance from the physical
theory in which the model is embedded. A measurement link involving
reference-frame calibration or telescope-tracking data has a high
conventional and methodological component, and remains directed toward the
extraction of a physical quantity. These links differ in profile, and the
differences matter. The hybridization framework makes those differences explicit without treating
each mixed case as a reason to posit a further primitive relation: mixed cases
occupy regions of the same determination space, with profiles that combine
features associated with neighboring prototypes.

This also clarifies the role of laws in the present analysis. Field equations,
boundary conditions, approximation schemes, and reference-frame conventions
enter the SEM through their function in the modeling episode. Their placement
leaves the metaphysics of lawhood open. A Humean may understand the relevant
equations as part of the best systematization of the physical mosaic; a
non-Humean may understand them as genuine modal constraints on physical
possibility, including constraints that are not time-evolution rules
\citep{817,818}. The argument below is compatible with both readings. What
matters for present purposes is that such structures contribute to the
determination profiles of the links.

The resulting picture is now clear enough to pose the central question. The
GP-B analysis involves a single directed dependence network whose links have
markedly different profiles. Why, then, does that network support a coherent
explanation rather than fragmenting into a mere sequence of unrelated
dependence claims?

\section{Dependence Monism}\label{sec:4}

The explanatory practice surrounding GP-B brings the central metaphysical
question into sharp focus. Suppose one asks why the experiment records the
relevant secular drift of the gyroscope spin axes. A physicist's answer moves
through the network: the SQUID gyroscope readouts, telescope-pointing information, and calibration procedures
support an inferred spin-axis drift; the drift is interpreted relative to a
reference-frame construction anchored by IM Pegasi and VLBI observations; the inferred drift is compared with the precession rate predicted by the weak-field general-relativistic model; that predicted rate depends on the off-diagonal gravitomagnetic sector of the
metric; the metric sector is fixed by Earth's
angular momentum and stress--energy distribution. The explanation traverses
the SEM from observation to representation to target-system structure.\footnote{An explanatory reconstruction may follow dependency links backward without reversing the determinations they represent. The diagram records selected dependencies within the modeling episode, rather than every inference its equations permit.} This traversal is philosophically significant. The explanation remains
conceptually continuous as the path crosses links with different profiles. Ordinary scientific explanation treats the chain as a
single intelligible answer to a ``why'' question. The word ``because'' retains
a stable explanatory role as the route moves through the structured network.

A pluralist may describe the explanation as involving distinct primitive relations coordinated through physical laws, mathematical constraints, and experimental practice. This account can accommodate both the differences among the links and their explanatory coordination. The monist proposal offers a more economical metaphysical interpretation by treating those differences as profiles of a single determination structure. Let \emph{primordial dependence} name the unique and unified determination
structure whose stable regions are articulated by familiar dependence idioms.
Causal, grounding-like, nomological, constitutive, and inferential idioms
remain legitimate because they mark recurrent profiles within that structure.
An analogy with spatial orientation helps here. Terms such as ``north'' and
``south'' allow us to navigate physical space by marking directions relative
to an orientation scheme. Similarly, these dependence idioms allow us to
navigate determination space by marking stable regions and routes within it.
Their usefulness lies in making one organized dependence space intelligible
under different explanatory conditions.

On the monist interpretation, the profile model introduced above makes this analogy precise. Paradigmatic
causation and grounding occupy different regions of determination space, and
the links in the GP-B explanation occupy further regions of the same space.
The route from instrument readouts to Earth’s angular momentum is therefore
not a jump between disconnected explanatory domains, but a path through a
single structured field of dependence.

This gives primordial dependence a specific role and provides a response to the worry articulated in \citet{819}. Wilson argues that a general relation of Grounding does no useful metaphysical work once the specific ``small-g'' relations---identity, realization, parthood, set membership, and so forth---are on the scene. A parallel challenge arises here: perhaps primordial dependence is only a new name for the many small-d dependence relations already used in science and metaphysics. The monist proposal treats those relations as stable profiles of one underlying determination structure, rather than as independent primitives supplemented by a further generic relation. On this account, primordial dependence supplies a common metaphysical basis for the coherence of heterogeneous explanatory links and for the systematic occurrence of hybrid profiles. Its unifying role is therefore substantive: the plurality of explanatory idioms articulates differences within one primitive structure.

This characterization also distinguishes the present view from weaker forms of
unification in the literature. For example, \citet{801} defends explanatory
priority monism: a single relation is explanatorily prior to causation,
grounding, and related explanation-backing relations, while those familiar
relations may remain ontologically genuine. The view developed here is
stronger and more directly metaphysical. Causation, grounding, and related
idioms are not treated as ontologically fundamental relations coordinated by a
further explanatory priority relation. They are treated as profile-types
within a unified determination space.

Dependence monism accounts for explanatory coherence across heterogeneous links by treating their differences as profiles of one primitive determination structure. GP-B illustrates this unifying role: target-level frame-dragging combines features associated with causation and grounding, while the wider explanatory network includes formal, representational, and measurement relations. This combination of explanatory unification and economy of metaphysical primitives provides an abductive reason to prefer the monist interpretation.

\section{Beyond Frame-Dragging}\label{sec:5}

The frame-dragging case supplies the detailed case study, but the pattern it
displays is more general. Many explanations in contemporary physics move
across a role-structured network connecting target-system parameters,
modeling resources, and observational records. The route may include physical
determination as represented by the theory, formal constraints inside a
model, calibration procedures, and inferential links. These elements can
compose a single explanatory path. A scientist can move from data to model to
target system, or from target-system assumptions to predicted observations,
without changing the subject of the explanation.

A clear example comes from gravitational-wave astronomy. The systems detected
by LIGO and Virgo are often compact binaries: pairs of dense objects, such as
black holes or neutron stars, orbiting one another. As the system loses energy
through gravitational radiation, the two bodies spiral inward, orbit faster,
and eventually merge. The process produces a characteristic signal in the
detector. The measured quantity is strain, a minute relative change in the
lengths of the detector arms. In many cases, the strain has a ``chirp'' form,
with frequency and amplitude increasing as the two bodies approach merger.

An explanation of such a signal crosses several kinds of dependence. The
shape of the signal depends on the masses, spins, distance, and orientation
of the source. It also depends on the relativistic model used to calculate
the gravitational waveform, the calibration of the detector, and the
statistical procedure used to infer source parameters from noisy data.
Waveform templates provide the main bridge between source and observation:
they are theoretically constructed signal patterns used to compare possible
sources with the observed strain record. In practice, a physicist may explain the chirp by saying that two compact
objects of certain masses and spins spiraled together and merged. Such an
answer is legitimate not in virtue of the ``raw'' strain record alone, but
because waveform modeling, detector calibration, and statistical inference
make it possible to connect the merger description to the observed signal
\citep[see, e.g.,][]{gwav}. The resulting dependence route is mixed. Source motion and gravitational-wave
propagation have strong physical and diachronic components. Waveform
templates depend on approximation methods and model-internal constraints.
The extraction of source parameters from detector data adds calibration
choices and probabilistic inference. These profiles differ, yet the
explanation remains coherent as it passes through them.

Effective field theories (EFTs) provide another example. An EFT
describes a system at a chosen scale by using the variables and symmetries
that matter at that scale. Details belonging to much higher energies are
summarized through effective parameters. This is why the method is so powerful: many low-energy phenomena can be
described accurately without explicit use of every detail of the deeper
high-energy theory. The descriptive machinery of an EFT typically includes an effective
Lagrangian, a compact way of listing the interaction terms allowed by the
symmetries of the problem. These terms are organized by their importance at
the energy scale under consideration. A cutoff marks the scale beyond which
the effective description is no longer expected to apply. Renormalization
tracks how the parameters of the theory change with scale. Matching
conditions connect the effective description either to a more detailed theory
or to empirical input \citep[cf.][for a general overview]{804}. As emphasized
by \citet{805}, EFT explanation is explicitly scale-relative: its domain of
validity is part of the content of the model.

Here too the explanatory route crosses links with different profiles. A
physicist explaining a measured scattering rate may cite an effective
interaction term, a symmetry constraint, a cutoff-dependent approximation,
and a fitted parameter. These elements jointly connect physical structure,
formal constraints, and empirical input within a specified regime of
applicability. Their coordination is what makes the explanation possible. The
present argument leaves open the metaphysical status of EFT laws or
Lagrangians; what matters here is the dependence profile they impose on the
links through which the explanation proceeds.

The significance of the above examples lies in the recurrence of the same
explanatory form. Where physical systems are accessed through substantial
modeling and inferential machinery, explanation often proceeds by crossing
links with different profiles while retaining a single directed structure.
The GP-B case is therefore a particularly clear instance of a wider pattern
in scientific representation, and this is what gives the appeal to dependence
monism its broader scope.

\section{Scientific Representation and Metaphysical Interpretation}\label{sec:6}

A natural concern at this stage is that the preceding discussion redescribes
familiar features of scientific modeling without yielding a genuinely
metaphysical payoff. The layered SEM framework answers this concern by
showing how structural features of modeling practice can constrain
metaphysical interpretation. It renders explicit patterns of coordination
that typically remain implicit, and thereby clarifies how metaphysical
commitments are negotiated within science itself.

A central feature of that practice is the way in which ontology, representation, and observation are coordinated under empirical pressure. It is often said that, when faced with anomalous data, scientists tend to revise representational elements---equations, approximations, auxiliary hypotheses, calibration models---before revising ontological commitments. While this heuristic captures something important, it can also be misleading if taken too literally. Ontology is rarely accessed or handled in isolation from representation. The descriptive layer functions as the conceptual lens through which ontological commitments are articulated and made precise. What counts as a physical configuration, which features of it are taken to be salient, and how it is expected to manifest observationally are all shaped by the representational framework in use. In turn, observational data acquire meaning only insofar as they are embedded in that framework.

This way of understanding scientific practice resonates with other accounts of
scientific models proposed in the literature. For example, according to
\citet{806}, models function as autonomous representational instruments that
coordinate theoretical principles, experimental setups, and data-analysis
procedures. They provide the means by which physical systems are rendered
tractable and observational outputs acquire physical significance. The layered SEM framework adds a dependence-theoretic articulation of this
point. It shows how target-system roles, descriptive structures, and
observational procedures support one another within a modeling episode. The
hybridization framework then allows the resulting links to be profiled for
metaphysical analysis, without detaching that analysis from the modeling
practice in which the links are identified.

The GP-B experiment provides a clear illustration of this. The raw satellite readouts, together with the VLBI tracking of IM Pegasi
against a background of distant quasars, do not by themselves determine
whether frame-dragging has been detected. What is read into those data depends on a background theoretical picture that specifies what counts as a gyroscope spin axis, what constitutes inertial drift, how reference frames are fixed, and how instrumental effects are modeled and corrected for. In this sense, the observational layer is inseparable from the descriptive layer that renders it intelligible. This point echoes the familiar thesis of the theory-ladenness of observation, but the layered SEM framework sharpens it by showing exactly where and how theoretical mediation enters the dependence structure linking physical configuration to empirical outcome.

This perspective also reframes the idea that scientists revise representation before ontology. What is often preserved under empirical stress is not an abstract theory taken in isolation, but a way of structuring the world through that theory. The classic case of the discovery of Neptune is instructive. Anomalies in Uranus' orbit prompted the postulation of an additional planet, while Newtonian gravitation was retained. This may seem a straightforward enlargement of ontology with no representational revision. Yet what astronomers sought to preserve was the Newtonian description of gravitational structure as a reliable way of organizing celestial motions. The ontological commitment to an additional planet was introduced precisely to maintain the worldly features compatible with that descriptive structure. The layered SEM framework makes this methodological pattern visible by showing how ontological and descriptive layers are adjusted together in response to observational tension, rather than traded off against one another in a simple hierarchy.

The same point is even clearer once scientific practice is understood as
involving a \emph{cascade} of SEMs. A single SEM represents one modeling
episode, not the whole temporal structure of inquiry. The observational
outputs of one episode can feed into the target-system commitments of a later
episode, which are then articulated through a revised descriptive layer and
tested again against observation. Unexpected phenomena can trigger new SEMs
that reorganize both ontology and representation. The transition from
classical mechanics to general relativity provides a large-scale example:
persistent anomalies and conceptual tensions motivate new commitments
concerning spacetime structure, new descriptive resources in the form of
Einstein's field equations, and a revised dependence network that better
accommodates the phenomena.

This cascade structure adds a diachronic dimension to the treatment of laws
and field equations. Across successive modeling episodes, field equations,
approximation schemes, boundary conditions, and calibration models may be
retained or revised as observational outputs are folded into
later target-system commitments. What matters for the SEM is their functional
position within inquiry: they help articulate target quantities, constrain
admissible models, and connect theoretical quantities to empirical procedures.
The placement of lawlike structures in the descriptive role is therefore part
of an evolving dependence network through which scientific practice coordinates
representation and empirical access.

The interdependence of ontological and descriptive roles also bears on a
familiar fault line in the philosophy of science: the debate between
scientific realism and antirealism. A realist will interpret the target-system role as
representing features of the world that exist independently of our theories,
including entities and structures that are not directly observable. An
antirealist may treat many such elements as theoretical posits whose value
lies in their contribution to empirical adequacy. The layered SEM framework is available to both attitudes. For the realist, it provides a way
of articulating how theoretical description progressively latches onto an
underlying physical structure through iterative empirical refinement. For the antirealist, it becomes a pragmatic
tool for tracking whether representational nodes capture the dependence
structure governing observable phenomena. 

The upshot is that the dependence analysis developed in this paper remains
open to a range of positions in the realism debate. Even readers who remain
agnostic about the metaphysical conclusions can accept the methodological
payoff of the framework. The layered SEM clarifies the space of possible
metaphysical interpretations by tying them to actual modeling architectures.
Those architectures exert pressure on metaphysical theorizing because they
show how explanation, representation, and empirical access are organized in
successful scientific practice. When that pressure is taken seriously, it
supports a unified conception of dependence while remaining compatible with
several views about lawhood and the ultimate status of unobservable entities.

\section{Conclusion}\label{sec:7}

This paper has pursued an interdisciplinary strategy that takes scientific
representation as a primary source of metaphysical insight. Rather than
beginning from abstract theses about laws, causation, or grounding, we started
from a concrete experimental case---the Gravity Probe~B measurement of
rotational frame-dragging---and from the layered modeling practices through
which that phenomenon is theoretically articulated and empirically accessed.
The guiding idea throughout has been that attention to the architecture of
scientific representation can constrain metaphysical interpretation in a
substantive way, without collapsing metaphysics into physics or treating
physical theory as metaphysically transparent.

The analysis developed earlier supports a broader methodological moral.
Metaphysical analysis in the philosophy of physics benefits from close
engagement with modeling practice and from explicit attention to the layered
roles played by theoretical structures, physical posits, and observational
procedures. The layered SEM framework displays the relevant architecture,
while the hybridization framework makes it possible to characterize the
profiles of the links that compose it. When this architecture is made
explicit, metaphysical parsimony and fidelity to scientific practice tend to
align. The plurality of explanatory vocabularies used in science is compatible
with a unified account of the dependence structure that underwrites them.

The framework developed here also leaves open important questions. Primordial dependence has been characterized primarily through its unifying
role within layered dependence networks; further work is needed to clarify how
differences in modal strength are represented within the determination space,
how the framework relates to supervenience and to more fine-grained accounts
of metaphysical explanation, and whether primordial dependence admits a more
explicit formal characterization. The treatment of
boundary conditions and background structures also warrants deeper analysis
across different theoretical contexts. Such elements often play several roles
at once: they help select a class of solutions, fix reference standards for
physically meaningful quantities, and determine which features of a model
count as genuine structure rather than representational surplus. More
generally, the layered SEM framework proposed here invites refinement, both in
developing principled criteria for layer assignment and in understanding how
multiple SEMs interact across theory change and empirical discovery.

The analysis nonetheless illustrates how metaphysical insight can be drawn
from scientific modeling when the latter is taken seriously on its own terms.
The approach defended here points toward a reorientation of metaphysical
inquiry: away from an ``armchair metaphysics'' proliferation of putatively
primitive relations, and toward a careful study of how structure, dependence,
and intelligibility emerge together within our best physical theories and
scientific practices.

\pdfbookmark[1]{Acknowledgments}{acknowledgments}
\begin{center}
\textbf{Acknowledgments}:
\end{center}
AV gratefully acknowledges financial support from the Polish National Science Centre, grant No. 2023/49/B/HS1/01091.

\bibliography{biblio}

\end{document}